%% file: s02-ai-crawler-first-fetch_arxiv.tex
\documentclass[sigconf,nonacm]{acmart}
\usepackage{enumitem}
\usepackage{tikz}
\usetikzlibrary{positioning}
\usepackage{colortbl}
\usepackage{tabularx}
\usepackage{subcaption}
\usepackage[most]{tcolorbox}
\usepackage[ruled,vlined,linesnumbered]{algorithm2e}
\usepackage{needspace}
\usepackage{placeins}
\usepackage{xurl}
\graphicspath{{./}}
\makeatletter\let\paragraph\noindentparagraph\let\ACM@origparagraph\noindentparagraph\makeatother
\setlist{itemsep=1pt,topsep=2pt,leftmargin=1.1em,labelsep=0.4em}
\definecolor{offblack}{HTML}{222222}
\definecolor{machinesilver}{HTML}{ABC2D7}
\definecolor{machinebright}{HTML}{DAE1E8}
\definecolor{computeblue}{HTML}{0052CC}
\definecolor{computebright}{HTML}{0663FC}
\definecolor{touchgrass}{HTML}{0D7F57}
\definecolor{grounded}{HTML}{7E562B}
\definecolor{rainyday}{HTML}{477584}
\definecolor{mandarin}{HTML}{E14923}
\colorlet{crawler}{computebright}
\colorlet{googlebot}{touchgrass}
\arrayrulecolor{machinesilver}

\newcommand{\reachrow}[3]{#1 & #2 & \csname accounts#3\endcsname
  & \csname reach#3\endcsname & \csname reachGoogle#3\endcsname
  & \csname gap#3\endcsname{} {\scriptsize [\csname gapLo#3\endcsname, \csname gapHi#3\endcsname]}
  & \csname lower#3\endcsname & \csname firstDay#3\endcsname
  & \csname byDayOneEighty#3\endcsname & \csname byGoogleDayOneEighty#3\endcsname \\}
\IfFileExists{generated/numbers.tex}{\input{generated/numbers.tex}}{}

\newtcolorbox{summarybox}{enhanced,breakable,before upper={\widowpenalty=10000\clubpenalty=10000},sharp corners,boxrule=0pt,frame hidden,colback=machinebright,left=6pt,right=6pt,top=4pt,bottom=4pt,before skip=8pt,after skip=4pt}
\AtBeginDocument{\parfillskip=0pt plus 0.5\columnwidth}

\begin{document}
\title{How soon AI crawlers fetch new pages: a paired comparison with Googlebot}
\subtitle{AI crawlers fetch less of every site, not later: a new page they miss in its first month mostly stays missed}
\author{Jens E. d'Hondt, PhD}\authornote{Corresponding author.}\email{jens@prerender.io}\affiliation{\institution{Prerender.io}\country{}}
\author{Joe Walsh}\affiliation{\institution{Prerender.io}\country{}}

\begin{abstract}
\small A new page on a website, such as a product or an article, can enter an AI system's own index or training corpus only after the system's crawler has fetched it.
How AI crawlers find and choose pages is undocumented, and the only published measurement of how soon they fetch new pages covers a single website.
In this work, we measure whether and when eight AI crawlers and two search crawlers fetch a site's new pages, using a Kaplan-Meier analysis of the time to first fetch, paired with smartphone Googlebot on the same pages, on \accountsPaired{} Prerender customer accounts from \cohortStart{} to \cohortEnd.
Within 30 days, the AI search crawlers reach \reachSearchMin{} to \reachSearchMax\% of the new pages on the median site and the training crawlers \reachTrainMin{} to \reachTrainMax\%, against \googleMin{} to \googleMax\% for Googlebot on the same pages, and the user-triggered fetcher ChatGPT-User reaches \reachChatGPTUser\%.
Most of what a crawler reaches, it reaches on the first day; by day 180 it adds \addedMin{} to \addedMax{} points, but the gap to Googlebot remains.
The gap is not specific to new pages: each crawler reaches a site's established pages about as often as its new ones, it favors the pages Googlebot fetches most, and its reach does not grow on the same sites over 20 months.
A bootstrap and a sign test over accounts find every gap significant.
We conclude that AI crawlers fetch a smaller share of each site, chosen by importance, rather than reaching new pages late.
Therefore, a page that is not among a site's most-fetched pages may stay out of an AI system's own index for months, while Google has it within days.
\end{abstract}
\maketitle

\section{Introduction}

Prerender renders JavaScript pages for crawlers.
When a crawler requests a page from a customer's site, the customer's integration forwards the request to Prerender, which returns a rendered copy and logs which crawler asked for which page on which day.
These crawlers feed different systems: a search engine's index~\cite{brin98,manning08}, the corpus on which a language model is trained~\cite{longpre24}, or the index and live lookups behind an AI answer engine such as ChatGPT search or Perplexity, which retrieves pages to ground its answers~\cite{lewis20}.
A system can only hold a page its crawler has fetched.
When a shop adds a product or a publisher posts an article, the new page is absent from every system whose crawler has not yet fetched it.
How soon each crawler fetches a new page, and whether it fetches it at all, therefore decides how soon the page can appear in the system behind it.
Search engines have long ordered their crawling to find valuable new content quickly within a limited budget~\cite{olston10}, but the AI operators, which started crawling the web only in recent years, do not document how their crawlers find and choose pages~\cite{openai26bots,anthropic26bots,perplexity26bots}.

\begin{figure}[t]
\centering
\includegraphics[width=\columnwidth]{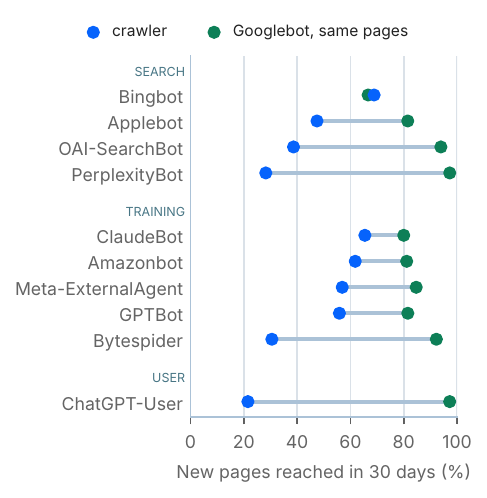}
\caption{\textbf{Within 30 days, every AI crawler reaches fewer of a site's new pages than Googlebot does on the same pages, from \reachChatGPTUser\% for ChatGPT-User to \reachClaudeBot\% for ClaudeBot; Bingbot keeps pace with Googlebot.}
For each crawler (blue), the share of new pages it fetched within 30 days of the first day on which either it or Googlebot fetched the page, and Googlebot's share of the same pages (green), on the median account; crawlers grouped by kind (Section~\ref{sec:prelim}). New pages from \cohortStart{} to \cohortEnd, on \accountsPaired{} accounts; crawlers as named by their user agent.}
\label{fig:teaser}
\end{figure}

To illustrate, consider a shop that publishes the page of a new running shoe.
On the median customer site, Googlebot fetches \reachGoogleOAISearchBot\% of such new pages within 30 days, while OAI-SearchBot, which builds the index behind ChatGPT's search, fetches \reachOAISearchBot\% of the same pages (Figure~\ref{fig:teaser}).
A shopper who asks ChatGPT for running shoes of that kind is answered from ChatGPT's index, and in most cases the new shoe is not in it.
Half a year later, OAI-SearchBot has fetched \byDayOneEightyOAISearchBot\% of these pages: the shoe that was missing after a month is, more often than not, still missing.

Published measurements of AI crawlers do not answer this question.
They fall short in at least one of the following ways: (a) they count requests or distinct pages over a vendor's whole network~\cite{vercel24,cloudflare25yir,cloudflare26uk}, which says how much a crawler fetches but not whether it fetches a given site's new pages, (b) the one measurement of first fetches of new pages covers a single website over three days~\cite{presenc26}, or, (c) they report ``AI crawlers'' as one group~\cite{kinsta26}, although a training crawler, a search crawler and a fetcher that runs when a user asks have different reasons to fetch a page.
This leads us to the research question of this paper:
\begin{quote}
\emph{Which share of a site's new pages does each AI crawler fetch, how soon, and why does it miss the others?}
\end{quote}

In this work, we measure the time from a page's first appearance in our data to each crawler's first fetch, for ten crawlers (eight of them AI crawlers), against smartphone Googlebot on the same pages.
A new page is a URL the crawlers have not fetched before, such as a product just added to a shop.
A page whose content changed under a URL the crawlers already hold, such as a product whose price was updated, is \emph{not} new: how soon crawlers fetch such a page again is a different question, which our companion study answers~\cite{dhondt26refetch}.
Our measurement differs from existing work in two ways.
First, it pairs each crawler with Googlebot on the same domain and the same pages, so that both meet a site of the same size and the same new pages, and it starts the clock on the first day on which either crawler of the pair fetched the page, so that neither crawler is favored by construction.
Second, it follows each page up to \followedTo{}, counting the pages not yet fetched, so that it can tell a crawler that reaches a page late from one that does not reach it at all, and it compares new pages with the site's established pages, so that it can tell a crawler that misses new pages from one that fetches few pages of any kind.

We start by discussing how crawlers find pages, our definitions and related work in Section~\ref{sec:prelim}.
Then, we present our contributions:
\begin{itemize}
  \item We define the time to first fetch of a new page, pairwise against Googlebot, and estimate it with the Kaplan-Meier estimator over accounts (Section~\ref{sec:method}).
  \item We show that within 30 days the AI search crawlers reach \reachSearchMin{} to \reachSearchMax\% of a site's new pages and the training crawlers \reachTrainMin{} to \reachTrainMax\%, against \googleMin{} to \googleMax\% for Googlebot, that ChatGPT-User reaches \reachChatGPTUser\%, and that a crawler reaches most of its pages on the first day and adds \addedMin{} to \addedMax{} points by day 180 (Sections~\ref{sec:res-reach} and~\ref{sec:res-time}).
  \item We show that the AI crawlers miss new pages because they fetch a smaller share of each site, not because they fail to discover them: each crawler reaches established pages about as often as new ones, favors the pages Googlebot fetches most, skips account and checkout pages, reaches a little more where it reads the sitemap, and is rarely refused (Sections~\ref{sec:res-breadth} and~\ref{sec:res-choice}).
  \item We show that the AI crawlers are not catching up with the web: on the same sites, their reach does not grow over 20 months (Section~\ref{sec:res-time-trend}).
\end{itemize}

\section{Preliminaries}\label{sec:prelim}

\subsection{How crawlers find and choose pages}\label{sec:crawling}

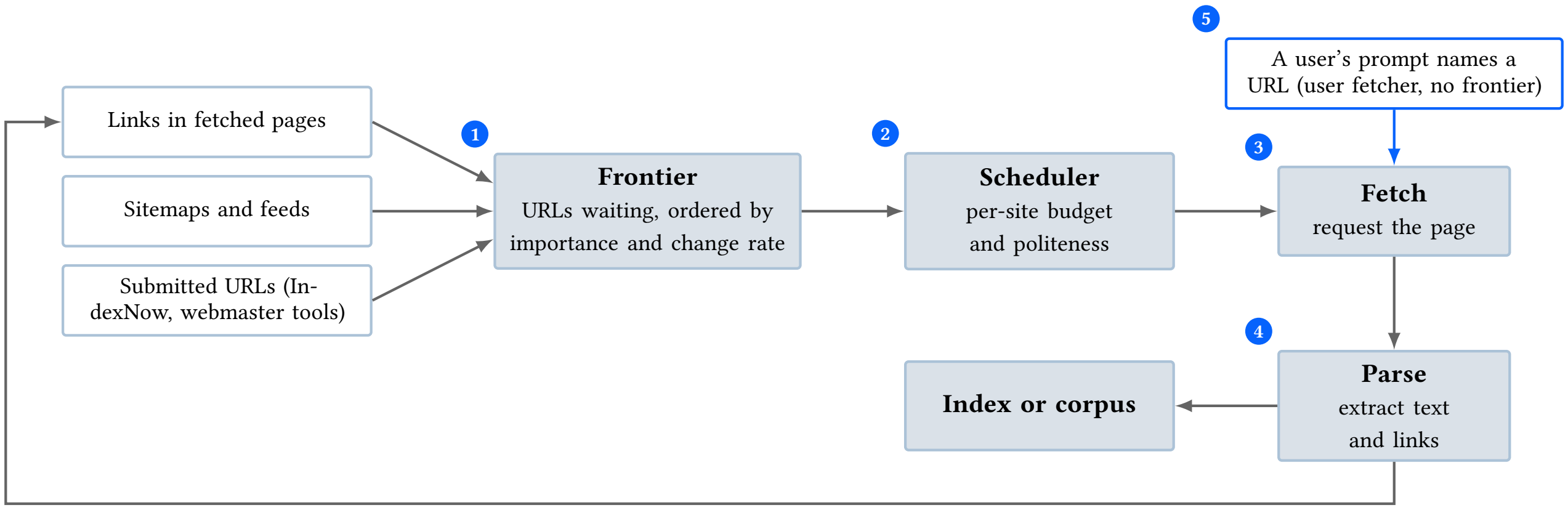
\begin{figure*}[t]
\centering
\begin{tikzpicture}[font=\small, node distance=0.5cm and 1.1cm,
    box/.style={draw=machinesilver, fill=machinebright, thick, rounded corners=1pt, align=center, minimum height=0.95cm, inner sep=4pt},
    src/.style={draw=machinesilver, thick, rounded corners=1pt, align=center, minimum height=0.75cm, text width=3.1cm, inner sep=3pt, font=\footnotesize},
    arr/.style={-latex, thick, draw=offblack!70},
    stepnum/.style={circle, fill=computebright, text=white, font=\scriptsize\bfseries, inner sep=1.2pt}]
  \node[src] (links) {Links in fetched pages};
  \node[src, below=0.18cm of links] (maps) {Sitemaps and feeds};
  \node[src, below=0.18cm of maps] (sub) {Submitted URLs (IndexNow, webmaster tools)};
  \node[box, right=1.3cm of maps, text width=3.0cm] (front) {\textbf{Frontier}\\ {\footnotesize URLs waiting, ordered by importance and change rate}};
  \node[box, right=1.1cm of front, text width=2.6cm] (sched) {\textbf{Scheduler}\\ {\footnotesize per-site budget and politeness}};
  \node[box, right=1.1cm of sched, text width=2.2cm] (fetch) {\textbf{Fetch}\\ {\footnotesize request the page}};
  \node[box, below=1.0cm of fetch, text width=2.2cm] (parse) {\textbf{Parse}\\ {\footnotesize extract text and links}};
  \node[box, text width=2.6cm] (store) at (sched |- parse) {\textbf{Index or corpus}};
  \node[src, above=0.6cm of fetch, text width=3.4cm, draw=computebright] (user) {A user's prompt names a URL (user fetcher, no frontier)};
  \draw[arr] (links.east) -- ([yshift=0.3cm]front.west);
  \draw[arr] (maps.east) -- (front.west);
  \draw[arr] (sub.east) -- ([yshift=-0.3cm]front.west);
  \draw[arr] (front) -- (sched);
  \draw[arr] (sched) -- (fetch);
  \draw[arr] (fetch) -- (parse);
  \draw[arr] (parse) -- (store);
  \draw[arr] (parse.south) -- ++(0,-0.45) -| ([xshift=-0.6cm]links.west) -- (links.west);
  \draw[arr, draw=computebright] (user) -- (fetch);
  \node[stepnum] at ([xshift=-0.2cm,yshift=0.2cm]front.north west) {1};
  \node[stepnum] at ([xshift=-0.2cm,yshift=0.2cm]sched.north west) {2};
  \node[stepnum] at ([xshift=-0.2cm,yshift=0.2cm]fetch.north west) {3};
  \node[stepnum] at ([xshift=-0.2cm,yshift=0.2cm]parse.north west) {4};
  \node[stepnum] at ([xshift=-0.2cm,yshift=0.2cm]user.north west) {5};
\end{tikzpicture}
\caption{\textbf{A crawler fetches only the URLs it has discovered and its scheduler lets through; a user fetcher skips both steps.}
(1) Discovered URLs wait in the \emph{frontier}, ordered by estimated importance and rate of change; they come from links in pages already fetched, from sitemaps and feeds, and from URLs submitted to the engine.
(2) A scheduler releases URLs within each site's budget and politeness limits.
(3) The page is fetched, (4) parsed, and stored in the index or corpus, while its links return to the frontier.
(5) A user fetcher fetches the URL a user's prompt names, without a frontier.
After the architecture described by Manning et al.~\cite{manning08} and Olston and Najork~\cite{olston10}.}
\label{fig:loop}
\end{figure*}

A crawler cannot fetch every page of the web, nor keep every fetched page current, so it fetches selectively and in a controlled order: its goals are to acquire valuable content quickly, eventually cover all worthwhile content, and keep its copies fresh, within each site's rate limits~\cite{olston10}.
Figure~\ref{fig:loop} shows the loop that the textbook architecture runs~\cite{manning08,olston10}.
A crawler learns of a URL in three ways: from the links in pages it has already fetched, from a site's sitemaps and feeds, which list a site's URLs with hints about their importance and how often they change, and from URLs that a site submits to the engine, for example through IndexNow~\cite{indexnow26faq} or a search engine's webmaster tools.
The discovered URLs wait in the \emph{frontier}, a queue that a prioritizer orders by estimated page importance or rate of change~\cite{olston10}.
A scheduler releases URLs from the frontier while respecting each site's limits, both what the site can serve (politeness) and how much the crawler judges the site worth (the site's \emph{crawl budget})~\cite{olston10}.
Each fetched page is parsed, its content goes to the index or the training corpus, and its links go back to the frontier.
Crawling began as a pure pull of linked pages; sitemaps and feeds added a push from the site's side, and modern commercial crawlers combine the two~\cite{olston10}.

Two properties of this loop decide whether a new page is fetched.
First, the page must be discovered, through a link, a sitemap or a submission.
Second, it must rank high enough in the frontier to be fetched within the site's budget.
A crawler that has discovered a page but gives the site a small budget fetches only the pages it ranks highest, so it misses new and established pages alike.
A crawler that does not discover new pages misses new pages in particular, even on a site whose established pages it fetches often.

To illustrate, consider a shop that adds the page of a new running shoe on a Monday, links it from its category page and lists it in its sitemap.
A crawler that reads the sitemap that day puts the shoe's URL in its frontier (step 1 in Figure~\ref{fig:loop}); its scheduler releases the URL if the page ranks among the pages the shop's budget covers (step 2), and the page is fetched on Tuesday (step 3).
A crawler that reads neither the sitemap nor the category page in the following weeks never puts the URL in its frontier, so it misses the shoe however large the shop's budget, while it keeps fetching the shop's established product pages, whose URLs it already holds.
A crawler that does hold the URL but gives the shop a small budget misses the shoe only if it ranks below the pages the budget covers, and then it misses the established pages of the same rank too.
Comparing a crawler's reach of new pages with its reach of established pages on the same site therefore separates the two, and Section~\ref{sec:res-breadth} does so.

Google and Bing document that they read sitemaps and accept submitted URLs~\cite{google26sitemaps,bing25sitemaps,indexnow26faq}.
OpenAI, Anthropic and Perplexity document what each of their crawlers is for, but not how it finds URLs or ranks them~\cite{openai26bots,anthropic26bots,perplexity26bots}.

\subsection{Definitions and notation}

\paragraph{Crawler.}
A \emph{crawler} is a program that fetches web pages on behalf of a system, such as a language model's training corpus, a search engine's index, or an AI answer engine that answers a user's prompt.
Every request a crawler sends carries a \emph{user agent}, a string that names the crawler, for example GPTBot, and we name crawlers by it.
Anyone can send any user agent, and our customer data hold no client IP addresses to check the claim, so we never state that a request came from GPTBot, only that it identified as GPTBot.

\paragraph{Kind.}
A crawler's \emph{kind} is what its operator documents it is for (Table~\ref{tab:crawlers}).
A \emph{search} crawler collects pages for an index that answers queries, a classic search engine's or an AI answer engine's.
A \emph{training} crawler collects pages for a language model's training corpus.
A \emph{user} fetcher retrieves a page only when a user's prompt needs it: OpenAI documents that ChatGPT-User is not used to crawl the web automatically~\cite{openai26bots}.
A user fetcher has no frontier (Figure~\ref{fig:loop}, step 5), so how many new pages it reaches says how often users ask about them, not how the operator crawls.
Meta, Apple and Amazon document more than one use for their crawler, so we class each by its main documented use: search for Applebot, training for Meta-ExternalAgent and Amazonbot.
ByteDance documents no use for Bytespider, and we class it with the training crawlers; since every result is reported per crawler, its kind only decides the group it is listed in.

\begin{table*}[t]
\centering\small
\caption{The crawlers, by kind, with what each operator documents its crawler is for.}
\label{tab:crawlers}
\begin{tabularx}{\linewidth}{@{}lllX@{}}
\toprule
Crawler & Operator & Kind & What the operator documents \\
\midrule
OAI-SearchBot & OpenAI & Search & Surfacing websites in ChatGPT's search; a site that blocks it is not shown in ChatGPT search answers~\cite{openai26bots} \\
PerplexityBot & Perplexity & Search & Surfacing and linking websites in Perplexity's results; not used for training~\cite{perplexity26bots} \\
Applebot & Apple & Search & Search in Spotlight, Siri and Safari; may also train Apple's models~\cite{apple26bots} \\
Bingbot & Microsoft & Search & Microsoft's search crawler \\
GPTBot & OpenAI & Training & Crawling content that may train OpenAI's foundation models; blocking it does not affect search~\cite{openai26bots} \\
ClaudeBot & Anthropic & Training & Collecting content that could contribute to model training~\cite{anthropic26bots} \\
Meta-ExternalAgent & Meta & Training & Training AI models, or improving products by indexing content~\cite{meta26bots} \\
Amazonbot & Amazon & Training & Improving Amazon's products and services; may train Amazon's models~\cite{amazon26bots} \\
Bytespider & ByteDance & Training & No purpose published by ByteDance \\
ChatGPT-User & OpenAI & User & Fetching pages for a user's request, not crawling automatically~\cite{openai26bots} \\
Perplexity-User$^\ast$ & Perplexity & User & Fetching pages when a user's question needs them~\cite{perplexity26bots} \\
\bottomrule
\multicolumn{4}{@{}l}{\footnotesize $^\ast$Measured only against its operator's search crawler (Section~\ref{sec:res-user}).}
\end{tabularx}
\end{table*}

\paragraph{Googlebot.}
Throughout, \emph{Googlebot} means the smartphone Googlebot user agent (the Googlebot string that contains ``Android''), the agent Google has crawled with since July 2024~\cite{google24mobile}.
Our companion study found that most requests sending the desktop Googlebot string are not from Google, against few for the smartphone string~\cite{dhondt26refetch}.
Googlebot shares its purpose with the search crawlers, so for them it is a fair baseline; for the training crawlers and the user fetcher it is a reference point, not a standard they should meet.

\paragraph{Page, account and domain.}
A \emph{page} is a URL path on a domain without its query string, so \texttt{/shoes?color=red} and \texttt{/shoes} are the same page.
An \emph{account} is one Prerender customer account, and it can hold several domains; a \emph{domain-month} is one domain in one month.

\paragraph{Fetch days.}
For each month, crawler and page, our data hold the set of days of the month on which the crawler fetched the page, in UTC.
A \emph{fetch} is any request the crawler sent for the page, whatever the response.
Since only days are kept, the times in this paper are exact to the day, and several fetches on one day count as one.

\paragraph{New page.}
A page is \emph{new} to a crawler pair in month $t$ when neither the crawler nor Googlebot fetched it in any month from \periodStart, when our data start, to the month before $t$.
The look-back therefore grows with $t$: three months for the first cohort, February 2025, and 22 months for the last, September 2026.
``New'' means new to our logs, not newly published: an old page that neither crawler of the pair fetched since \periodStart{} counts as new, and the shorter look-back of the early cohorts lets more such pages in.
Within new pages we tell apart those that none of the ten crawlers fetched before (\emph{new to all}) and those that another crawler fetched first (\emph{new to the pair}); the results pool both, since the gap to Googlebot holds in each (Section~\ref{sec:res-reach}).
A page the pair fetched in the three months before $t$ is \emph{established}, and a page the pair fetched earlier but not in those three months is left out, since it is neither new nor part of the pages the pair keeps fetching.\footnote{The window is three months because that is the whole look-back of the first cohort: a longer window would hold fewer months of history in the early cohorts than in the late ones, so that their established pages would not be comparable. The window matters only where established pages are used, and Section~\ref{sec:res-breadth} shows that lengthening it to all history leaves the comparison of new with established pages unchanged.}
A page that changed, such as a product whose price was updated, is not new: our data hold no page content, so it counts as established like any other known page.

\paragraph{Time to first fetch.}
For a new page, its \emph{anchor} is the first day on which either the crawler or Googlebot fetched it, and each crawler's \emph{time to first fetch} is the number of days from the anchor to its own first fetch, 0 for the crawler that fetched on the anchor day.
The anchor is pairwise on purpose: had it been the first fetch by any crawler, the busiest crawler would fetch most pages on day 0 by construction.
A page the crawler has not fetched by \followedTo, the last day of our data, is \emph{censored}: we only know that its time to first fetch is longer than the days we followed it.
For an established page, the same definition applies with the pair's first fetch day of the month as the anchor, and the next fetch on or after it.

\paragraph{Kaplan-Meier estimator.}
Survival analysis studies how long subjects wait for an event when some leave the observation before it happens.
The Kaplan-Meier estimator~\cite{kaplan58} estimates, for every waiting time $k$, the share of subjects still waiting after $k$, counting each censored subject for as long as it was observed~\cite{klein03}.
Here, a subject is a page, the event is the crawler's first fetch, and one minus the estimate is the share of pages reached within $k$ days.

\subsection{Problem definition}

\noindent\textbf{Problem 1 (Reach curve).}
Given a crawler $c$ and an account $a$, let $P_{c,a}$ be the new pages of $a$'s paired domain-months (Section~\ref{sec:pairing}), each with the crawler's and Googlebot's time to first fetch or censoring time.
Estimate the \emph{reach curve}, the share of the pages fetched within $k$ days of the anchor (Figure~\ref{fig:times} plots one per crawler),
\[
R_{c,a}(k) = 1 - \prod_{j \le k} \Bigl(1 - \frac{e_j}{n_j}\Bigr),
\]
where $e_j$ is the number of pages of $P_{c,a}$ the crawler first fetched on day $j$ and $n_j$ the number not yet fetched and still followed on day $j$; take its median over accounts, $R_c(k)$, and compare it with Googlebot's $G_c(k)$ on the same pages.
\emph{Intuitively, $R_c(30)$ is the share of a typical customer's new pages the crawler fetched within a month, and $R_c(180)$ within half a year.}

\noindent\textbf{Problem 2 (Why pages are missed).}
For the same pairs, compare $R_c(30)$ on new pages with the same share on established pages, and split it by properties of the page: how often Googlebot fetched it, its type, its depth, and whether the crawler read the site's sitemap.
\emph{Intuitively, if a crawler misses new and established pages alike, it fetches a small share of the site; if it misses new pages only, it does not discover them.}

The inputs are only the days on which each crawler fetched each page, the page's path, and the response status.
No page content, no client IP address and no publication date enter the measurement.
As such, a first fetch says that a crawler fetched a page, not that the system behind it indexed, learned from or cited it.

\subsection{Related work}

\paragraph{Crawl ordering.}
How a crawler should order its frontier is an old question for search engines.
Olston and Najork survey the policies that rank URLs by importance, such as link-based scores~\cite{brin98}, or by how often pages change~\cite{cho03refresh}, so that a crawler with a limited budget fetches the most valuable pages first~\cite{olston10}.
These works design the order from the crawler's side.
We observe from the sites' side which new pages deployed crawlers actually fetch, without knowing their order.

\paragraph{Volume and share of traffic.}
Cloudflare reports each crawler's share of requests across its network~\cite{cloudflare25yir} and how its traffic splits by purpose~\cite{cloudflare25c}, Vercel and MERJ measured the volume of each AI crawler and whether it runs JavaScript~\cite{vercel24}, and Botify measured the growth of OpenAI's crawling against Google's in enterprise logs~\cite{botify26}.
A crawler that fetches the same 1{,}000 pages every day and one that fetches 1{,}000 new pages every day send the same number of requests, so these counts cannot say whether a crawler reaches a site's new pages.

\paragraph{Breadth.}
Cloudflare reports that Googlebot reaches about 1.70 times as many unique URLs as ClaudeBot and 1.76 times as many as GPTBot across its network~\cite{cloudflare26uk}.
Pooled over a network, a count of unique URLs mixes how many sites a crawler visits with how much of each site it fetches, and it does not separate new pages from established ones.

\paragraph{First fetch of new pages.}
Presenc AI published 300 new pages on one domain in March 2026, followed them for 72 hours, and reports when AI crawlers first requested them~\cite{presenc26}.
One site over three days cannot say how a crawler treats sites in general, nor whether a page it missed is reached later.

\paragraph{Refetch times.}
Our companion study measured how long each of the same crawlers takes to fetch a page \emph{again}, against Googlebot on the same domains~\cite{dhondt26refetch}.
The present study measures the first fetch: refetching keeps a known page current, while a first fetch decides whether the system has the page at all.

To the best of our knowledge, no published work measures across many sites which share of their new pages each AI crawler fetches, how soon, and against which baseline.
Since there is no published figure to compare against, our baseline is Googlebot on the same pages, with Bingbot alongside as a second search crawler.

\section{Methodology: measuring the reach of new pages across sites and crawlers}\label{sec:method}

Measuring which new pages a crawler reaches involves two key challenges.
First, a crawler's reach depends on the site as much as on the crawler: a site whose new pages are deep in a large catalog gives every crawler fewer of them.
Second, a page a crawler has not fetched yet may be fetched tomorrow, so a share counted at one moment mixes late pages with missed ones.
Our measurement addresses these challenges in three steps: (a) it pairs each crawler with Googlebot on the same domain in the same month and on the same pages, (b) it follows each new page from the pair's first fetch to the end of the data, and, (c) it estimates the reach curve per account with the Kaplan-Meier estimator and takes the median over accounts, with intervals from a bootstrap over accounts.
We now present the pairing (Section~\ref{sec:pairing}), followed by the following of pages (Section~\ref{sec:counting}), and finally the aggregation and the splits behind Problem~2 (Section~\ref{sec:summary}).
Table~\ref{tab:config} lists every setting with its reason; unless mentioned otherwise, all results use it.

\begin{table*}[t]
\centering\small
\caption{Default configuration. Unless mentioned otherwise, every result in Section~\ref{sec:results} uses these settings.}
\label{tab:config}
\begin{tabularx}{\linewidth}{@{}lXX@{}}
\toprule
Setting & Value & Reason \\
\midrule
Data & \periodStart{} to October 2026 & Every month for which our data hold fetch days per page; November 2026 is held out for a confirmation \\
Cohorts & New pages first fetched by the pair from \cohortStart{} to \cohortEnd{} (\nCohorts{} months) & Three months of look-back before, 30 days of follow-up after \\
Follow-up & To \followedTo & The end of the data \\
Pairing & Crawler and Googlebot each 1{,}000+ requests on the domain in the month & Both crawlers active on the site that month, as in our companion study~\cite{dhondt26refetch} \\
User pairing & User fetcher and its operator's search crawler each \userMinRequests+ requests on the domain in the month & Perplexity-User rarely sends 1{,}000 requests to one domain in a month \\
Pages & Paths that answered with a 2xx status for most of the pair's requests that month; scanners' probes and asset paths left out & A page that redirects or is gone is not a page a crawler should index \\
Smallest cell & An account counts with 50+ new pages in the cell; a cell needs 20+ accounts & One page more or less moves an account's share by at most two points; no number rests on a few customers \\
Interval & 95\%, bootstrap over accounts, 2{,}000 resamples, fixed seed & Accounts are the independent unit \\
Tests & Sign test over accounts, Holm-corrected over the ten crawlers & Pages of one site share its crawl budget, so they are not independent \\
\bottomrule
\end{tabularx}
\end{table*}

\subsection{Pairing each crawler with Googlebot}\label{sec:pairing}

Without pairing, a crawler that visits mostly large catalogs would look like a crawler that misses new pages.
We remove this by comparing two crawlers only on domains where both crawl, in the same month, and only on the pages either of them fetched.
Formally, a domain-month $(d,t)$ is \emph{paired} for crawler $c$ when both $c$ and Googlebot made at least 1{,}000 requests to $d$ in $t$.
Over our data, \domainMonthsPaired{} crawler domain-months on \accountsPaired{} accounts are paired.
A page enters the comparison when either crawler of the pair fetched it in a paired month, so a page only Googlebot fetched counts as missed by the crawler, and the reverse.
Pages that neither crawler fetched are invisible to us, as to any study of crawler logs; Section~\ref{sec:concl} returns to what this means.

\paragraph{User fetchers against their search crawler.}
A user fetcher is paired a second time, with its own operator's search crawler in place of Googlebot: ChatGPT-User with OAI-SearchBot, and Perplexity-User with PerplexityBot.
The pairing, the pages, the anchor and the following are the same, with \userMinRequests{} requests in place of 1{,}000 (Table~\ref{tab:config}).
This pairing asks whether the user fetcher reaches pages its search crawler does not.

\subsection{Following each page across months}\label{sec:counting}

For each crawler pair and page, we merge the page's fetch days over all its rows (one per user agent string and set of query parameter names), find the anchor, and look for each crawler's first fetch on or after the anchor, in the rest of the month and then in every later month up to \followedTo.
To illustrate, consider a page that Googlebot first fetches on 3 March 2026 and GPTBot on 10 March: the anchor is 3 March, Googlebot's time to first fetch is 0 days and GPTBot's 7.
A page that GPTBot never fetches is censored after 242 days, the days from 3 March to \followedTo: it counts as not yet reached on each of those days, and then leaves the estimate, neither dropped nor counted as reached.
Beyond 30 days, our data keep the times in bins (up to 45, 60, 90, 120 and 180 days and beyond), which is exact at every bin edge, the days at which we report.

\subsection{Aggregation over accounts, and the splits behind Problem 2}\label{sec:summary}

For each crawler and account, we pool the new pages of all its paired domain-months from \cohortStart{} to \cohortEnd{} and estimate the reach curve $R_{c,a}(k)$, then take the median over accounts, so that a customer with many domains or many months counts once.
Every page of these cohorts was followed for at least 30 days, so the share within 30 days needs no estimate: it is the share of pages reached, the same on the curve.
Googlebot's curve is built the same way on the same pages.

For Problem~2, we repeat the 30-day share per account on groups of pages and compare the medians:
\begin{enumerate}
  \item \textbf{Established pages,} with their anchor and next fetch as defined in Section~\ref{sec:prelim}.
  \item \textbf{Googlebot's fetch days:} the number of days Googlebot fetched the page in the 30 days from the anchor (1, 2 to 3, or 4 or more), a proxy for the weight Googlebot gives the page.
  \item \textbf{Page type:} read from the path by rules: account and checkout pages, search, tag and author pages, information pages (about, terms, help), articles, products and categories by the words in the path, and otherwise a \emph{detail} page when the last segment is an identifier or a long slug, and a \emph{listing} page when not. Each account's share for a type is divided by its share for all its new pages, so that a site's mix of types does not drive the result.
  \item \textbf{Sitemaps:} on the domain-months where some crawler's sitemap requests reach Prerender, the share on those where the crawler itself fetched a sitemap that month against those where it did not, within the same account.
  \item \textbf{Crawl waste:} the share of a site's \emph{main pages} (established pages fetched without query parameters, search pages left out) that a crawler reached, by how much of the site's crawling goes to URLs with query parameters, such as sorted, filtered or tracked copies of a page. We measure the latter as the share of Googlebot's requests to the site that carried query parameters, so that it describes the site and not the crawler being compared: a crawler's own share would fall whenever it fetches more main pages.
\end{enumerate}
To see whether a crawler catches up over time, we compare the same accounts' 30-day share in the cohorts of February to September 2025 and of March to September 2026.

\section{Results}\label{sec:results}

The purpose of our experiments was threefold: (a) to measure which share of a site's new pages each crawler reaches and how soon, against Googlebot, (b) to explain the misses by the site's established pages and by properties of the pages, and, (c) to test whether the AI crawlers catch up over time.
We do not assess whether a system indexed, learned from or cited a page, nor which pages exist that no crawler fetched (Section~\ref{sec:prelim}).

\paragraph{Data.}
Our data hold, for every customer site, month, crawler user agent and page, the days on which the page was fetched, from \periodStart{} on.
The cohorts hold \newPages{} billion new pages, counting a page once for each crawler it was paired with, on \accountsNew{} accounts with at least 50 of them.
These are Prerender's customers, mostly sites built on JavaScript frameworks, and a crawler appears only when the customer's integration forwards its requests to Prerender.
The results therefore describe how crawlers treat these sites, not the web as a whole.

\paragraph{What the logs hold.}
Prerender logs a crawler's request whether or not it renders the page: a page served from the cache, a fresh render, and a cache miss that Prerender declines to render each leave a row with the page and the response status.
Some requests leave no row at all: those for domains or paths a customer told Prerender to ignore, those for static files, and those refused because a trial ran out or a subscription is being cancelled.
A page that answered most of a pair's requests with an error, such as the status 504 that Prerender returns when it declines to render, counts as refused and is left out (Table~\ref{tab:config}).

\paragraph{Baselines.}
Smartphone Googlebot on the same pages is the baseline (Section~\ref{sec:prelim}); Bingbot, the other search engine's crawler, is reported alongside as a second search crawler.

\paragraph{Metrics.}
The headline metric is the share of new pages a crawler reached within 30 days on the median account, $R_c(30)$, against Googlebot's on the same pages; the \emph{gap} is the median over accounts of the difference, in points.
The reach curve gives the share by any day, and the share reached on day 0, over the share reached within 30 days, says how much of a crawler's reach comes at once.

\paragraph{Significance tests.}
We test whether a crawler's 30-day share differs from Googlebot's in two ways, both with accounts as the independent unit.
First, a bootstrap over accounts gives a 95\% interval for the median gap; an interval that excludes 0 marks a significant gap.
Second, a sign test counts the accounts on which the crawler reached a smaller share than Googlebot and asks whether that count differs from one half; it is corrected for testing ten crawlers with Holm's method~\cite{holm79}.
We do not use the log-rank test, the textbook test for comparing two Kaplan-Meier curves~\cite{klein03}, because it treats every page as independent: pages of one site share its crawl budget, so with millions of pages the test would call any gap significant.

\subsection{Reach of new pages within 30 days}\label{sec:res-reach}

\begin{table*}[t]
\centering\small
\caption{Reach of new pages within 30 days and 180 days, per crawler, against Googlebot on the same pages, \cohortStart{} to \cohortEnd. Shares in \%, on the median account; brackets are 95\% bootstrap intervals over accounts. Gap: the median over accounts of Googlebot's 30-day share minus the crawler's, in points. Lower on: the share of accounts on which the crawler reached fewer new pages than Googlebot. Day 0: the share of the crawler's 30-day reach that came on the anchor day. G: Googlebot. Crawlers as named by their user agent.}
\label{tab:reach}
\setlength{\tabcolsep}{4pt}
\begin{tabular}{@{}llrrrrrrrr@{}}
\toprule
 & & & \multicolumn{2}{c}{Within 30 days} & & & & \multicolumn{2}{c}{Within 180 days} \\
\cmidrule(lr){4-5}\cmidrule(l){9-10}
Crawler & Kind & Accounts & Crawler & G & Gap & Lower on & Day 0 & Crawler & G \\
\midrule
\reachrow{PerplexityBot}{Search}{PerplexityBot}
\reachrow{OAI-SearchBot}{Search}{OAISearchBot}
\reachrow{Applebot}{Search}{Applebot}
\reachrow{Bingbot}{Search}{Bingbot}
\midrule
\reachrow{Bytespider}{Training}{Bytespider}
\reachrow{GPTBot}{Training}{GPTBot}
\reachrow{Meta-ExternalAgent}{Training}{MetaExternalAgent}
\reachrow{Amazonbot}{Training}{Amazonbot}
\reachrow{ClaudeBot}{Training}{ClaudeBot}
\midrule
\reachrow{ChatGPT-User}{User}{ChatGPTUser}
\bottomrule
\end{tabular}
\end{table*}

Figure~\ref{fig:teaser} plots, for each crawler, the share of new pages it reached within 30 days on the median account, next to Googlebot's share of the same pages, and Table~\ref{tab:reach} gives the numbers.
We see that every AI crawler reaches fewer new pages than Googlebot.
Among the search crawlers, PerplexityBot reached \reachPerplexityBot\% against Googlebot's \reachGooglePerplexityBot\%, OAI-SearchBot \reachOAISearchBot\% against \reachGoogleOAISearchBot\%, and Applebot \reachApplebot\% against \reachGoogleApplebot\%.
Among the training crawlers, the share runs from \reachBytespider\% for Bytespider and \reachGPTBot\% for GPTBot to \reachClaudeBot\% for ClaudeBot, against \reachGoogleClaudeBot{} to \reachGoogleBytespider\% for Googlebot on the same pages.
The user fetcher ChatGPT-User reached \reachChatGPTUser\%, the fewest.
Bingbot is the exception: it reached \reachBingbot\%, as many as Googlebot's \reachGoogleBingbot\% on the same pages.

Every gap of an AI crawler is significant: its bootstrap interval excludes 0, and the sign test rejects parity (all \signMaxP{} after Holm's correction), while for Bingbot it does not (p = \pBingbot).
The gaps are not driven by a few large customers: without the 10 largest accounts, no crawler's median share moves by more than \maxShiftNoTen{} points.
Pooled over all pages instead of taken per account, the shares rank the AI crawlers in nearly the same order (Spearman's $\rho$ = \pooledRankCorr).
Nor do the gaps come from mixing the two groups of new pages (Section~\ref{sec:prelim}): \newAllShare\% of the new pages are new to all ten crawlers, and on these OAI-SearchBot reached \reachNewAllOAISearchBot\% against Googlebot's \reachGoogleNewAllOAISearchBot\%, while on the pages another crawler fetched first it reached \reachNewPairOAISearchBot\% against \reachGoogleNewPairOAISearchBot\%; GPTBot reached \reachNewAllGPTBot{} and \reachNewPairGPTBot\%, against \reachGoogleNewAllGPTBot{} and \reachGoogleNewPairGPTBot\% for Googlebot.

Note that Googlebot's share differs between pairings: the pages paired with PerplexityBot are those either crawler fetched, and since PerplexityBot fetched few of them, Googlebot fetched almost all, while on the pages paired with ClaudeBot both crawlers left some unfetched.
The gaps are therefore best read within a row.

\begin{summarybox}\textbf{Summary.} Every AI crawler reaches fewer of a site's new pages within a month than Googlebot: the search crawlers \reachSearchMin{} to \reachSearchMax\% against \googleSearchMin{} to \googleSearchMax\% for Googlebot on the same pages, and the training crawlers \reachTrainMin{} to \reachTrainMax\% against \googleTrainMin{} to \googleTrainMax\%. A new page is, for most AI crawlers, more likely missing than present after its first month.
\end{summarybox}

\subsection{Time to first fetch}\label{sec:res-time}

\begin{figure*}[t]
\centering
\includegraphics[width=\textwidth]{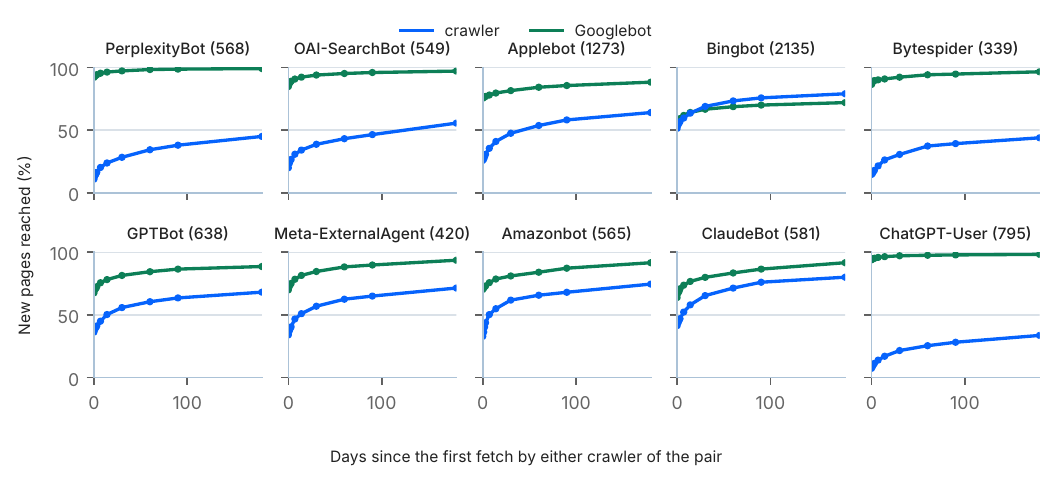}
\caption{\textbf{A crawler reaches most of its new pages on the first day and adds slowly after; none of the AI crawlers closes its gap to Googlebot within half a year.}
Each panel is one crawler: the share of new pages it had fetched within $k$ days of the anchor, for $k$ from 0 to 180 (blue), and Googlebot's on the same pages (green), on the median account (Kaplan-Meier, Section~\ref{sec:summary}); the number of accounts in brackets. Points at 0, 1, 2, 3, 7, 14, 30, 60, 90 and 180 days, joined by lines. Crawlers as named by their user agent.}
\label{fig:times}
\end{figure*}

Figure~\ref{fig:times} plots each crawler's reach curve against Googlebot's, from the anchor day to half a year later.
We see that a crawler reaches most of its new pages at once: of what it reached within 30 days, the AI search and training crawlers reached \firstDayMin{} to \firstDayMax\% on the anchor day itself, GPTBot \firstDayGPTBot\% and ClaudeBot \firstDayClaudeBot\% (Table~\ref{tab:reach}).
PerplexityBot (\firstDayPerplexityBot\%) and ChatGPT-User (\firstDayChatGPTUser\%) are slower to start.
After 30 days, the curves keep rising, but slowly: by day 180, the AI crawlers add \addedMin{} to \addedMax{} points, so that OAI-SearchBot reaches \byDayOneEightyOAISearchBot\% and GPTBot \byDayOneEightyGPTBot\%, while Googlebot also rises, to \byGoogleDayOneEightyOAISearchBot{} and \byGoogleDayOneEightyGPTBot\% on the same pages.
This is expected, since a crawler that discovers a page through the same channels as Googlebot (Figure~\ref{fig:loop}) learns of it at about the same time, and then either ranks it high enough to fetch it at once or leaves it in the frontier, from which only a few pages a month are released.
Therefore, the AI crawlers are not late to new pages; they fetch fewer of them, and the ones they miss mostly stay missed.

\begin{summarybox}\textbf{Summary.} The AI crawlers are not slow to new pages, they skip most of them: what they reach, they mostly reach on the first day, and after a month they add only \addedMin{} to \addedMax{} points by half a year. A page an AI crawler missed in its first month is likely still missing after six.
\end{summarybox}

\subsection{New pages against the site's established pages}\label{sec:res-breadth}

\begin{figure}[t]
\centering
\includegraphics[width=\columnwidth]{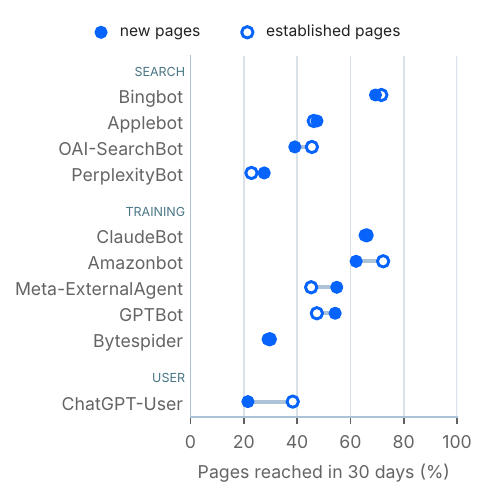}
\caption{\textbf{Each AI crawler reaches a site's new pages about as often as its established pages; only ChatGPT-User reaches fewer new ones.}
For each crawler, the share of new pages (filled) and of established pages (open) it reached within 30 days on the median account, on the accounts with 50+ pages of each. Crawlers grouped by kind, as named by their user agent.}
\label{fig:breadth}
\end{figure}

If a crawler misses new pages because it does not discover them, it should reach the site's established pages, which it has known for months, far more often than its new ones.
Figure~\ref{fig:breadth} plots both shares per crawler.
We see that they are about equal: the median account's share of new pages over its share of established pages lies between \newOverOldMin{} and \newOverOldMax{} for the AI search and training crawlers, and the crawlers rank alike on both (Spearman's $\rho$ = \breadthRankCorr).
OAI-SearchBot reached \reachOAISearchBot\% of new pages and \reachOldOAISearchBot\% of established ones, GPTBot \reachGPTBot\% and \reachOldGPTBot\%, and ClaudeBot \reachClaudeBot\% and \reachOldClaudeBot\%, while Googlebot reached \reachOldGoogleOAISearchBot\% of the established pages paired with OAI-SearchBot.
This does not depend on the three-month window that defines established pages (Section~\ref{sec:prelim}).
Counting as established every page the pair fetched in any earlier month, which adds the \lapsedShare\% of known pages that the pair had not fetched in the three months before, gives ratios between \newOverAllMin{} and \newOverAllMax{} and $\rho$ = \breadthRankCorrAll.
The pages added this way are reached no more often than new ones, with ratios of new over added pages between \newOverLapsedMin{} and \newOverLapsedMax, as expected of pages the crawlers have stopped fetching, but they are too few to move the comparison.
We did not test windows shorter than three months.
This can be attributed to the crawl budget of Section~\ref{sec:crawling}: a crawler that gives a site a small budget fetches the same small share of every page, whether it learned of the page yesterday or a year ago.
ChatGPT-User is the exception, with a ratio of \newOverOldChatGPTUser: it reached \reachChatGPTUser\% of new pages and \reachOldChatGPTUser\% of established ones.
This is expected of a user fetcher, since users ask about pages that exist and are known, and a page needs time to be linked to and talked about.

\begin{summarybox}\textbf{Summary.} The AI crawlers do not miss new pages for being new: they fetch a smaller share of every page a site has, new or established. Getting a new page discovered is therefore not enough; it has to be among the pages a crawler's budget for the site covers.
\end{summarybox}

\subsection{Which pages the crawlers choose}\label{sec:res-choice}

\begin{figure*}[t]
\centering
\includegraphics[width=\textwidth]{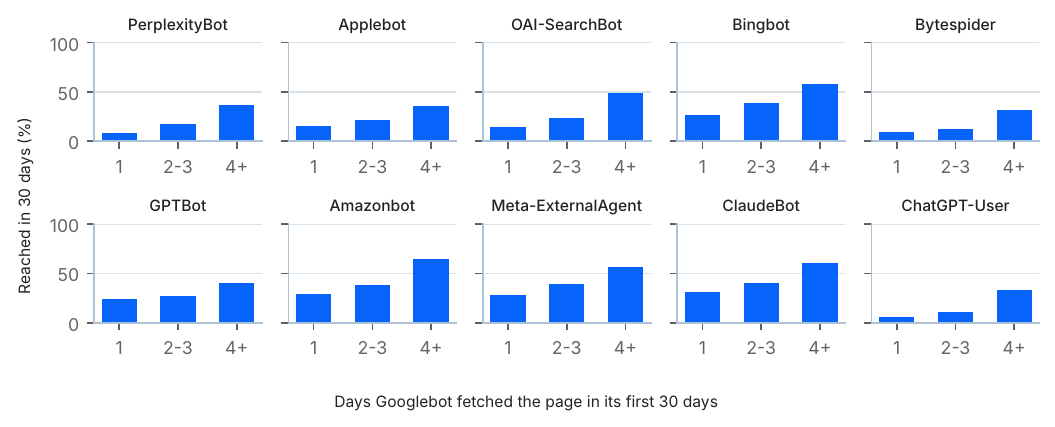}
\caption{\textbf{The more often Googlebot fetches a new page, the more likely every AI crawler fetches it too.}
Each panel is one crawler: the share of new pages it reached within 30 days on the median account, by the number of days Googlebot fetched the page in the same 30 days (1, 2 to 3, 4 or more). Crawlers as named by their user agent.}
\label{fig:importance}
\end{figure*}

\paragraph{Importance.}
If a crawler with a small budget fetches the pages it ranks highest, it should favor the pages a search engine also treats as important.
Figure~\ref{fig:importance} plots each crawler's share of new pages by how many days Googlebot fetched the page in its first 30 days.
We see that every crawler reaches more of the pages Googlebot fetches often: GPTBot reached \impOneGPTBot\% of the pages Googlebot fetched on one day and \impFourGPTBot\% of those it fetched on four days or more, OAI-SearchBot \impOneOAISearchBot\% and \impFourOAISearchBot\%, and PerplexityBot \impOnePerplexityBot\% and \impFourPerplexityBot\%.
Most new pages are of the first kind: Googlebot fetched \gDaysShareOne\% of the new pages it reached on one day only, and \gDaysShareFour\% on four days or more.
This confirms, for deployed AI crawlers, the importance ordering that crawling research prescribes~\cite{olston10}, though we cannot tell whether the crawlers share Google's signals or reach the same conclusions on their own, for example from links.

\paragraph{Page types.}
Detail pages, listings and products, which hold \kindShareDetail, \kindShareListing{} and \kindShareProduct\% of the new pages, are reached at the rate of the crawler's other pages on the same site.
The exception is pages for accounts, carts, checkout and login: the AI crawlers reached them at \relAccountApplebot{} (Applebot) to \relAccountMetaExternalAgent{} (Meta-ExternalAgent) times their usual rate, while Googlebot reached them at \relGoogleAccountGPTBot{} times its own, so the AI crawlers avoid pages that hold no content.
ChatGPT-User leans most to articles (\relArticleChatGPTUser{} times its usual rate) and to pages fetched with query parameters (\relQueryChatGPTUser{} times), the pages users link to.

\paragraph{Sitemaps.}
A sitemap request reaches Prerender only where the customer's integration forwards it, which \accountsSitemapVisible{} accounts' integrations do in at least one month.
On these sites, in the months in which some crawler's sitemap requests are visible, a crawler reached more new pages in the months in which it fetched a sitemap itself than in those in which it did not: \sitemapDiffGPTBot{} points for GPTBot (\sitemapAccountsGPTBot{} accounts), \sitemapDiffClaudeBot{} for ClaudeBot (\sitemapAccountsClaudeBot) and \sitemapDiffOAISearchBot{} for OAI-SearchBot (\sitemapAccountsOAISearchBot), within the same accounts.
This should not be interpreted as an effect of the sitemap: a crawler may fetch a sitemap in the months in which it gives a site more budget anyway.

\begin{figure*}[t]
\centering
\includegraphics[width=\textwidth]{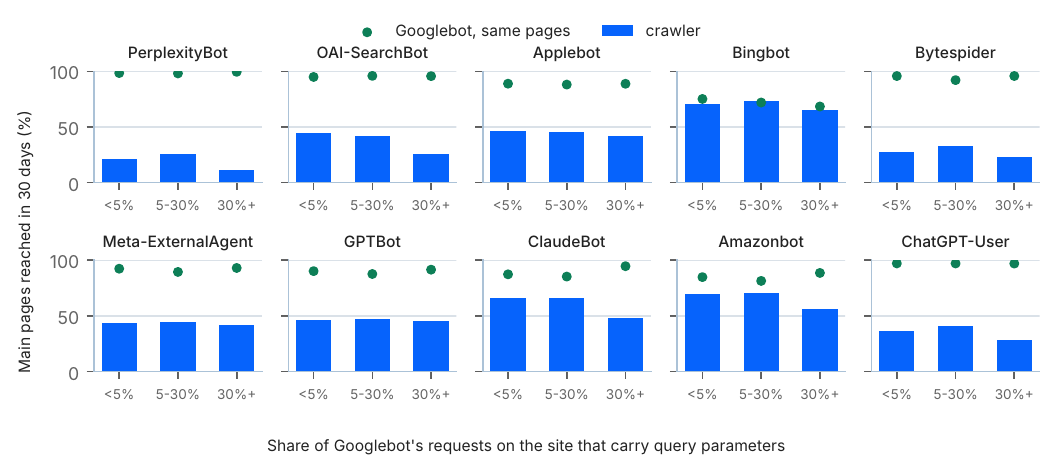}
\caption{\textbf{Sites whose crawling goes largely to URLs with query parameters do not get consistently fewer of their main pages fetched by AI crawlers.}
Each panel is one crawler: the share of the site's main pages it reached within 30 days on the median account (bars), and Googlebot's on the same pages (dots), by the share of Googlebot's requests to the site that carried query parameters. Bands with fewer than 20 accounts left out. Crawlers as named by their user agent.}
\label{fig:waste}
\end{figure*}

\begin{figure*}[t]
\centering
\includegraphics[width=\textwidth]{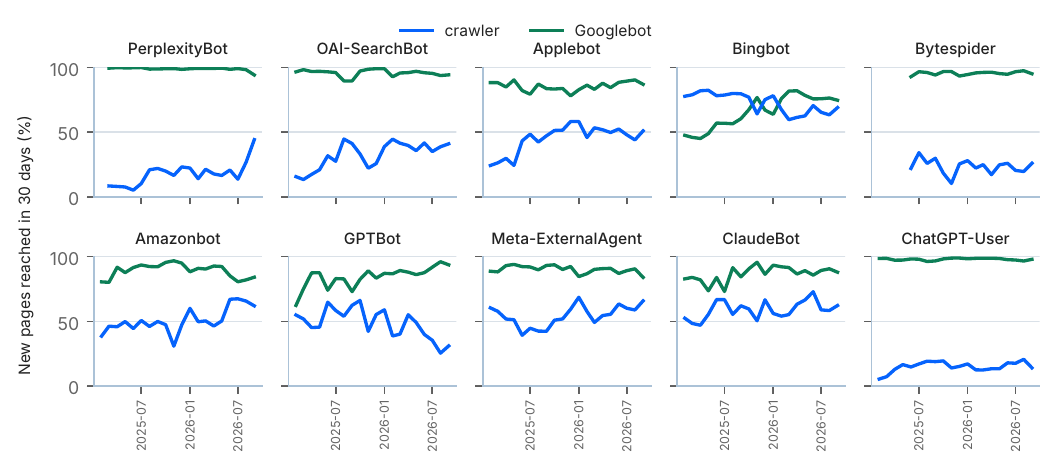}
\caption{\textbf{The gaps hold in every cohort month; where a crawler's monthly median rises, it is because new sites entered, not because the crawler reached more on the same sites.}
Each panel is one crawler: the share of new pages it reached within 30 days on the median account in each cohort month (blue), and Googlebot's (green); months with fewer than 20 accounts left out. Crawlers as named by their user agent.}
\label{fig:cohorts}
\end{figure*}

\paragraph{Crawl waste.}
A crawler that spends its budget on sorted, filtered or tracked copies of a site's pages may have less of it left for the main pages.
Few sites have many such URLs: on the median site, \wasteMedian\% of Googlebot's requests carried query parameters, and on \wasteHighShare\% of the \wasteAccounts{} sites, 30\% or more did.
Figure~\ref{fig:waste} plots each crawler's reach of main pages by this share.
On the sites at 30\% or more, OAI-SearchBot reached \wasteHighOAISearchBot\% of the main pages against \wasteLowOAISearchBot\% on the sites under 5\%, and PerplexityBot \wasteHighPerplexityBot\% against \wasteLowPerplexityBot\%, while Googlebot reached as many on both.
Only PerplexityBot's difference is significant (\wasteDiffPerplexityBot{} points, interval \wasteDiffLoPerplexityBot{} to \wasteDiffHiPerplexityBot); GPTBot (\wasteDiffGPTBot) and Meta-ExternalAgent (\wasteDiffMetaExternalAgent) show almost none.
Over all sites, the share and an AI crawler's reach barely rank together ($|\rho| \le \wasteRhoMax$), whereas the site's size does ($\rho$ from \wasteRhoSizeMax{} to \wasteRhoSizeMin): larger sites get a smaller share of their main pages fetched.
On the same accounts, from 2025 to 2026, the \changeAccountsCut{} sites whose share fell by 10 points or more saw the AI crawlers' reach of their main pages change by \changeReachCut{} points, against \changeReachKept{} for the \changeAccountsKept{} sites whose share held; the difference (\changeDiff{} points) has an interval from \changeDiffLo{} to \changeDiffHi.
Our data therefore do not show that cutting parameter URLs raises AI crawlers' reach of a site's main pages.
They cannot show why a site's share changed either, since robots.txt rules, canonical tags and removed links never reach Prerender.

\paragraph{Refused requests.}
A crawler may also miss pages because the site refuses it.
The median account answered a fraction of \refusedGPTBot{} of GPTBot's requests and \refusedOAISearchBot{} of OAI-SearchBot's with 403, 429 or a server error, and at most \refusedNinetyApplebot\% for nine accounts out of ten for any AI crawler, so refusals do not explain the gap.
Robots.txt rules, which tell a crawler not to request a path at all, do not reach Prerender~\cite{dhondt26refetch}, so we cannot measure them; a path a site disallows for a crawler is missed by our count whether or not the crawler would have chosen it.

\begin{summarybox}\textbf{Summary.} Within their smaller budget, the AI crawlers choose the pages Googlebot fetches most, skip account and checkout pages, and are rarely refused; a site's parameter URLs do not consistently take the place of its main pages. A new page that a site links to prominently, so that crawlers treat it as important, has the best chance to be among the pages they fetch.
\end{summarybox}

\subsection{Over time: are the AI crawlers catching up?}\label{sec:res-time-trend}

A natural objection is that the AI crawlers are young: Googlebot has crawled the web for decades, and the AI crawlers may simply not have caught up yet.
Three of our results speak against this.
First, a new page is new to every crawler, so Googlebot's head start on the old web does not help it find a page published yesterday; only a better way of discovering and choosing pages does.
Second, the AI crawlers reach established pages, which they have had months to find, no more often than new ones (Section~\ref{sec:res-breadth}).
Third, a crawler that is catching up should reach more of the same sites' new pages over time.
Figure~\ref{fig:cohorts} plots each crawler's 30-day share per cohort month.
Some monthly medians rise, but the set of sites changes with the months, as customers started forwarding AI crawlers to Prerender at different times.
On the same accounts, from the cohorts of 2025 to those of 2026, OAI-SearchBot moved \panelChangeOAISearchBot{} points (\panelAccountsOAISearchBot{} accounts), PerplexityBot \panelChangePerplexityBot{} and ClaudeBot \panelChangeClaudeBot, GPTBot moved \panelChangeGPTBot, and only Applebot (\panelChangeApplebot) and Meta-ExternalAgent (\panelChangeMetaExternalAgent) rose by more than five points, staying far below Googlebot.

\begin{summarybox}\textbf{Summary.} The AI crawlers are not catching up: on the same sites, their reach of new pages stayed about the same from 2025 to 2026, and GPTBot's fell. The gap is a choice of how much of each site to fetch, not a backlog.
\end{summarybox}

\subsection{User fetchers against their search crawler}\label{sec:res-user}

A user fetcher fetches a page when a user's prompt needs it, without a frontier (Section~\ref{sec:prelim}), so it might reach pages its operator's search crawler skips.
We paired ChatGPT-User with OAI-SearchBot on \userAccountsChatGPTUser{} accounts, and Perplexity-User with PerplexityBot on \userAccountsPerplexityUser{} (Section~\ref{sec:pairing}).
Of the new pages ChatGPT-User fetched within 30 days, OAI-SearchBot had not fetched \uUnseenMonthChatGPTUser\% by then on the median account, and \uUnseenEverChatGPTUser\% it had still not fetched by \followedTo{} (interval \uUnseenEverLoChatGPTUser{} to \uUnseenEverHiChatGPTUser\%); for Perplexity-User and PerplexityBot, these shares were \uUnseenMonthPerplexityUser{} and \uUnseenEverPerplexityUser\%.
Where both fetched a new page, neither came first consistently: ChatGPT-User on \uUserFirstChatGPTUser\% of these pages, OAI-SearchBot on \uSearchFirstChatGPTUser\%, and both on the same day on the rest.
How many new pages a user fetcher reaches depends on how often users ask about them: ChatGPT-User reached \uReachChatGPTUser\% of the new pages in its pairs within 30 days, against \uReachSearchChatGPTUser\% for OAI-SearchBot, while Perplexity-User reached \uReachPerplexityUser\%, against \uReachSearchPerplexityUser\% for PerplexityBot (shares of the pages either crawler of the pair fetched, so not comparable with Table~\ref{tab:reach}).
The user fetchers therefore behave partly independently of their search crawlers, but a site cannot call on them: they reach a page only once a user asks about it, and ChatGPT-User reached a site's new pages less often than its established ones (Section~\ref{sec:res-breadth}).

\begin{summarybox}\textbf{Summary.} The user fetchers reach some new pages their search crawler never fetches, but only those users ask about. A site cannot trigger them, so they do not make up for a new page missing from the search crawler's share of the site.
\end{summarybox}

\section{Guidelines for publishers}\label{sec:guidelines}

\begin{table}[t]
\centering\small
\caption{Guidelines for publishers. M: follows from our measurements; D: derived from documentation or reasoning, not tested here.}
\label{tab:guidelines}
\setlength{\tabcolsep}{4pt}
\begin{tabularx}{\linewidth}{@{}>{\raggedright\arraybackslash}p{2.6cm}>{\raggedright\arraybackslash}X c@{}}
\toprule
Primary concern & What to do & Basis \\
\midrule
A new page in AI search & Make it important: link it prominently & M, D \\
\midrule
Knowing it was fetched & Check the logs in the first days & M \\
\midrule
Discovery & Keep the sitemap current & M, D \\
\midrule
Access & Do not refuse the crawlers you want & M, D \\
\bottomrule
\end{tabularx}
\end{table}

Based on our results, we provide the following guidelines for a publisher who wants a new page to reach AI systems, summarized in Table~\ref{tab:guidelines}.
\begin{itemize}
  \item In the case of \textbf{a new page that should appear in AI search}, give it the signals of an important page. \emph{Measured:} every AI crawler reached more of the new pages Googlebot fetched often, for example GPTBot \impFourGPTBot\% of those Googlebot fetched on four days or more against \impOneGPTBot\% of those it fetched on one day (Section~\ref{sec:res-choice}). \emph{Derived:} crawlers rank their frontier by importance, which links from prominent pages raise~\cite{olston10,brin98}.
  \item In the case of \textbf{knowing whether a crawler has the page}, check the site's own logs in the first days after publishing. \emph{Measured:} what an AI crawler reaches, it mostly reaches on the anchor day, and a page missed after a month is likely missed after six (Section~\ref{sec:res-time}). Verify the requester's IP address against the operator's published ranges, since user agents can be spoofed~\cite{dhondt26refetch}.
  \item In the case of \textbf{discovery}, keep the sitemap current and, for Bing, submit new URLs. \emph{Measured:} crawlers reached a few points more in the months they read the sitemap, an association, not a proven effect (Section~\ref{sec:res-choice}). \emph{Derived:} Google and Bing document reading sitemaps and accepting submitted URLs~\cite{google26sitemaps,bing25sitemaps,indexnow26faq}; the AI operators do not document either.
  \item In the case of \textbf{access}, make sure the site does not refuse the crawlers it wants. \emph{Measured:} refusals were rare on our customers' sites. \emph{Derived:} a site that blocks OAI-SearchBot is not shown in ChatGPT search answers~\cite{openai26bots}.
\end{itemize}
These guidelines were obtained on Prerender customer domains where both the crawler and Googlebot are busy, from \cohortStart{} to \cohortEnd.

\FloatBarrier\section{Conclusions}\label{sec:concl}

We considered the problem of which share of a site's new pages an AI crawler fetches and how soon, and measured it for ten crawlers against smartphone Googlebot on the same pages, with a measurement that (a) holds the site, the month and the pages fixed, and (b) follows each page to the end of the data, counting the pages not yet fetched.
Our evaluation revealed that within 30 days the AI search crawlers reached \reachSearchMin{} to \reachSearchMax\% of a site's new pages and the training crawlers \reachTrainMin{} to \reachTrainMax\%, against \googleMin{} to \googleMax\% for Googlebot, and ChatGPT-User \reachChatGPTUser\%.
They reached most of these on the first day, added \addedMin{} to \addedMax{} points by half a year, reached established pages about as often as new ones, favored the pages Googlebot fetches most, and did not reach more of the same sites over 20 months.

We conclude that AI crawlers fetch a smaller share of each site, chosen by importance, rather than reaching new pages late.

\paragraph{Limitations and next steps.}
Crawler identity rests on the user agent, which can be spoofed; our companion study bounds how much this moves refetch times~\cite{dhondt26refetch}, and only client IP addresses on customer sites could settle it here.
``New'' means new to our logs: an old page that neither crawler of a pair fetched since \periodStart{} counts as new, and pages that no crawler fetched are invisible, which raises every crawler's share alike.
Only crawlers that customers forward to Prerender appear, only domains where both the crawler and Googlebot are busy enter, a page is a path, and robots.txt rules are not visible to us.
A first fetch shows that a crawler has a page, not that the system behind it indexed, learned from or cited it.
The crawl-waste result is an association: whether cutting parameter URLs frees budget for a site's main pages needs an experiment that changes them on chosen sites.
The study was chosen after exploring August 2026; next, the same queries run unchanged on November 2026, which no part of this study has used, and a controlled experiment, publishing pages with and without prominent links, can test whether importance causes the choice.

\paragraph{Conflict of interest.}
The author works for Prerender, a company that sells server-side rendering, and so has a commercial interest in understanding how crawlers behave.

\bibliographystyle{plainurl}
\bibliography{refs}

\end{document}

%% file: generated/numbers.tex

\newcommand{\accountsPaired}{2,677}
\newcommand{\domainMonthsPaired}{218,795}
\newcommand{\accountsNew}{2,240}

\newcommand{\reachClaudeBot}{65}
\newcommand{\reachGoogleClaudeBot}{80}

\newcommand{\reachBingbot}{69}
\newcommand{\reachGoogleBingbot}{67}

\newcommand{\reachApplebot}{47}
\newcommand{\reachGoogleApplebot}{81}

\newcommand{\reachOAISearchBot}{39}
\newcommand{\reachGoogleOAISearchBot}{94}

\newcommand{\reachBytespider}{31}
\newcommand{\reachGoogleBytespider}{92}

\newcommand{\reachPerplexityBot}{28}
\newcommand{\reachGooglePerplexityBot}{97}

\newcommand{\reachChatGPTUser}{22}

\newcommand{\reachGPTBot}{56}

\newcommand{\signMaxP}{$p<10^{-4}$}
\newcommand{\pBingbot}{1.00}
\newcommand{\newPages}{1.7}
\newcommand{\cohortStart}{February 2025}
\newcommand{\cohortEnd}{September 2026}
\newcommand{\nCohorts}{20}
\newcommand{\followedTo}{31 October 2026}
\newcommand{\periodStart}{November 2024}

\newcommand{\pooledRankCorr}{0.93}
\newcommand{\maxShiftNoTen}{1}

\newcommand{\byDayOneEightyGPTBot}{68}
\newcommand{\byGoogleDayOneEightyGPTBot}{89}
\newcommand{\firstDayGPTBot}{81}

\newcommand{\firstDayClaudeBot}{76}

\newcommand{\firstDayChatGPTUser}{40}

\newcommand{\firstDayPerplexityBot}{48}

\newcommand{\byDayOneEightyOAISearchBot}{56}
\newcommand{\byGoogleDayOneEightyOAISearchBot}{97}

\newcommand{\reachOldChatGPTUser}{38}

\newcommand{\newOverOldChatGPTUser}{0.60}
\newcommand{\reachOldClaudeBot}{66}

\newcommand{\reachOldGPTBot}{47}

\newcommand{\reachOldOAISearchBot}{46}
\newcommand{\reachOldGoogleOAISearchBot}{96}

\newcommand{\breadthRankCorr}{0.83}
\newcommand{\newOverAllMin}{0.86}
\newcommand{\newOverAllMax}{1.13}
\newcommand{\breadthRankCorrAll}{0.87}
\newcommand{\newOverLapsedMin}{1.00}
\newcommand{\newOverLapsedMax}{1.57}

\newcommand{\lapsedShare}{13}

\newcommand{\googleMin}{80}
\newcommand{\googleMax}{97}
\newcommand{\reachSearchMin}{28}
\newcommand{\reachSearchMax}{47}
\newcommand{\googleSearchMin}{81}
\newcommand{\googleSearchMax}{97}
\newcommand{\reachTrainMin}{31}
\newcommand{\reachTrainMax}{65}
\newcommand{\googleTrainMin}{80}
\newcommand{\googleTrainMax}{92}

\newcommand{\reachNewAllGPTBot}{55}
\newcommand{\reachGoogleNewAllGPTBot}{84}
\newcommand{\reachNewPairGPTBot}{56}
\newcommand{\reachGoogleNewPairGPTBot}{73}

\newcommand{\reachNewAllOAISearchBot}{39}
\newcommand{\reachGoogleNewAllOAISearchBot}{96}
\newcommand{\reachNewPairOAISearchBot}{37}
\newcommand{\reachGoogleNewPairOAISearchBot}{86}

\newcommand{\newAllShare}{77}

\newcommand{\addedMin}{12}
\newcommand{\addedMax}{17}

\newcommand{\firstDayMin}{48}
\newcommand{\firstDayMax}{81}
\newcommand{\newOverOldMin}{0.86}
\newcommand{\newOverOldMax}{1.13}

\newcommand{\panelChangeApplebot}{+11}

\newcommand{\panelChangeClaudeBot}{+0}

\newcommand{\panelChangeGPTBot}{-8}

\newcommand{\panelChangeMetaExternalAgent}{+9}
\newcommand{\panelAccountsOAISearchBot}{143}

\newcommand{\panelChangeOAISearchBot}{+1}

\newcommand{\panelChangePerplexityBot}{+2}

\newcommand{\impOneGPTBot}{24}

\newcommand{\impFourGPTBot}{40}

\newcommand{\impOneOAISearchBot}{15}

\newcommand{\impFourOAISearchBot}{49}
\newcommand{\impOnePerplexityBot}{8}

\newcommand{\impFourPerplexityBot}{37}
\newcommand{\gDaysShareOne}{66}

\newcommand{\gDaysShareFour}{11}

\newcommand{\relAccountApplebot}{0.08}

\newcommand{\relArticleChatGPTUser}{1.22}

\newcommand{\relGoogleAccountGPTBot}{1.11}

\newcommand{\relAccountMetaExternalAgent}{0.27}

\newcommand{\kindShareDetail}{54}
\newcommand{\kindShareListing}{25}
\newcommand{\kindShareProduct}{12}

\newcommand{\relQueryChatGPTUser}{1.64}

\newcommand{\accountsSitemapVisible}{4,192}

\newcommand{\sitemapAccountsClaudeBot}{94}
\newcommand{\sitemapDiffClaudeBot}{+6}

\newcommand{\sitemapAccountsGPTBot}{113}
\newcommand{\sitemapDiffGPTBot}{+10}

\newcommand{\sitemapAccountsOAISearchBot}{65}
\newcommand{\sitemapDiffOAISearchBot}{+3}

\newcommand{\refusedOAISearchBot}{$2.3 \times 10^{-4}$}

\newcommand{\refusedNinetyApplebot}{6}

\newcommand{\refusedGPTBot}{$3.5 \times 10^{-4}$}

\newcommand{\userMinRequests}{100}
\newcommand{\userAccountsChatGPTUser}{1,197}
\newcommand{\userAccountsPerplexityUser}{567}
\newcommand{\uUnseenMonthChatGPTUser}{32}

\newcommand{\uUnseenEverChatGPTUser}{21}
\newcommand{\uUnseenEverLoChatGPTUser}{20}
\newcommand{\uUnseenEverHiChatGPTUser}{23}

\newcommand{\uUserFirstChatGPTUser}{31}

\newcommand{\uSearchFirstChatGPTUser}{27}

\newcommand{\uUnseenMonthPerplexityUser}{33}

\newcommand{\uUnseenEverPerplexityUser}{15}

\newcommand{\uReachChatGPTUser}{61}
\newcommand{\uReachSearchChatGPTUser}{84}

\newcommand{\uReachPerplexityUser}{6}
\newcommand{\uReachSearchPerplexityUser}{98}

\newcommand{\wasteHighOAISearchBot}{25}

\newcommand{\wasteLowOAISearchBot}{45}

\newcommand{\wasteHighPerplexityBot}{11}

\newcommand{\wasteLowPerplexityBot}{22}

\newcommand{\wasteDiffGPTBot}{-1}

\newcommand{\wasteDiffMetaExternalAgent}{-3}

\newcommand{\wasteDiffPerplexityBot}{-10}
\newcommand{\wasteDiffLoPerplexityBot}{-15}
\newcommand{\wasteDiffHiPerplexityBot}{-2}

\newcommand{\wasteRhoMax}{0.09}
\newcommand{\wasteRhoSizeMin}{-0.14}
\newcommand{\wasteRhoSizeMax}{-0.55}
\newcommand{\wasteMedian}{1}
\newcommand{\wasteAccounts}{2,510}
\newcommand{\wasteHighShare}{10}

\newcommand{\changeDiff}{+3}
\newcommand{\changeDiffLo}{-3}
\newcommand{\changeDiffHi}{+8}
\newcommand{\changeAccountsCut}{58}
\newcommand{\changeReachCut}{+3}

\newcommand{\changeAccountsKept}{661}
\newcommand{\changeReachKept}{+0}